\documentclass[11pt]{article}
\usepackage[a4paper,margin=2.5cm]{geometry}
\usepackage[utf8]{inputenc}
\usepackage[T1]{fontenc}
\usepackage{lmodern}
\usepackage{amsmath,amssymb}
\usepackage{graphicx}
\usepackage{booktabs}
\usepackage{xcolor}
\usepackage[font=small,labelfont=bf]{caption}
\usepackage[colorlinks=true,linkcolor=blue,citecolor=blue,urlcolor=blue]{hyperref}
\usepackage{url}

\newif\ifmarked
\markedfalse
\newcommand{\rev}[1]{\ifmarked{\color{red}\relax#1}\else#1\fi}   % arXiv version (after the AJP reports)
\newcommand{\revo}[1]{#1}   % earlier revisions

\newcommand{\dd}{\mathrm{d}}
\renewcommand{\vec}[1]{\mathbf{#1}}

\title{Getting out of the water: waves, vortices and the take-off\\ of a parawing foil board}
\author{Giancarlo Reali\\[2pt]
\small Bright Solutions S.r.l., Via degli Artigiani 27, 27010 Cura Carpignano (PV), Italy\\
\small \href{mailto:g.reali@brightsolutions.it}{g.reali@brightsolutions.it}}
\date{}

\begin{document}
\maketitle

\begin{abstract}
A parawing foil board is a surfboard carried above the water by a small underwater wing, the foil,
and pulled by a hand-held soft kite, the parawing. The most interesting moment of a session is
the take-off: the rider, standing on a board that floats, pumps it rhythmically while the parawing
pulls, until the foil carries the whole weight and the board leaves the water. We use this
sequence to introduce, in the order in which they appear, a set of classical ideas of fluid
dynamics: the ring waves of a bobbing body, the Doppler resonance \revo{$\tau=U\omega/g=1/4$ of a source oscillating at angular frequency $\omega$ while
moving at speed $U$}, Kelvin's ship wake and the wave-resistance hump, lift and circulation, the
Knoller--Betz propulsion of a flapping wing, the delay of lift described by Wagner and Theodorsen,
and the reverse von K\'arm\'an street. Two simple numerical models, both validated against
classical results, describe the board as a moving pressure patch that radiates linear gravity
waves and the foil as a thin plate that sheds a free vortex wake. Coupled to the equation of
motion of the board, they reproduce the take-off and show that pumping lowers the wind needed to
get out of the water\rev{, provided the foil is kept away from stall; once out of the water, the board
stays up in a lighter wind than it needs to take off}. \rev{The derivations and the approximations are
explained in appendices, and the} codes and the movies are provided as material for student projects.
\end{abstract}

\section{Introduction}
\label{sec:intro}

Hydrofoil boards are a recent addition to water sports. A small wing, the \emph{foil}, is mounted
on a mast about one metre below a short surfboard; above a speed of a few metres per second its
lift supports rider and board, and the board flies above the water with very little drag. In
\emph{parawing} foiling the propulsion comes from a hand-held soft kite with no rigid frame. Seen
from the shore the sport looks paradoxical: in a breeze that would hardly move a sailing dinghy,
a rider stands on a board that floats, starts a rhythmic up-and-down motion of the legs, and after
a few seconds the board rises out of the water and glides away silently\revo{ (Fig.~\ref{fig:sequence})}.

\revo{\begin{figure}[!htb]
\centering\includegraphics[width=\textwidth]{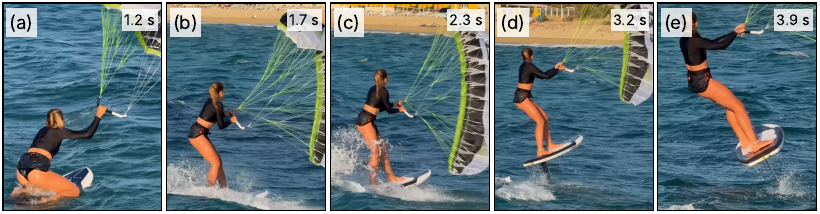}
\caption{Five frames from \rev{a video of a real take-off~\cite{Kornelli}}, with their times in the \rev{video}: (a)~the rider kneels on the floating
board and opens the parawing; (b)~standing, the board ploughs the water and makes waves; (c)~the board
skims at higher speed; (d)~the foil lifts the board out of the water; (e)~flight. Frame (a) is from a
different shot of the same take-off. Video: Alina Kornelli / Amocean Studios (@alinakornelli). \rev{\copyright\ Alina Kornelli / Amocean Studios, used with permission. Not covered by the license of this article.}}
\label{fig:sequence}
\end{figure}}

This article is about those few seconds. The emergence of the board from the water is a short
sequence of distinct physical regimes, and each one is a textbook topic of fluid dynamics that
students usually meet in isolation, with examples a century old: the ship, the aeroplane wing,
the swing. Here they appear one after the other, in a single device, with numbers that can be
estimated from the data sheets of commercial boards and foils\revo{. The floating board, pumped up and
down, is a bobbing cork that radiates ring waves; as it starts moving, the rings are Doppler-shifted, and
at only 0.4~m/s the board outruns the waves it emits, at the critical value $\tau=U\omega/g=1/4$; at a few
metres per second it drags a Kelvin wake and meets a maximum of the wave resistance, the \emph{hump};
meanwhile the foil, pumped through the water, is a flapping wing that gives thrust and a growing lift,
and sheds a wake of vortices; when its lift equals the weight, the board leaves the water.}

A delightful introduction to \revo{the bobbing cork} is a comic book by J.-P.~Petit~\cite{Petit1983}, where Anselme
Lanturlu pushes a finger into a bath and watches the bulge of water being removed ``by an
oscillatory mechanism'' through concentric surface waves. The bobbing board does the same, with a
periodic rather than impulsive push, and then starts moving.

The article is written for an upper-level undergraduate course in mechanics or fluid dynamics,
or for a computational physics course\revo{; it requires Newton's laws, elementary wave theory, Fourier
transforms and the concept of lift. Sections~\ref{sec:system}--\ref{sec:pumping} can be used as lecture
material, Sec.~\ref{sec:emergence} combines the pieces in a simulation, and Sec.~\ref{sec:projects} lists
projects\rev{. The appendices give the derivations, the two numerical models, the approximations
explained in elementary terms, the flight after lift-off and the solutions of the projects; the codes
and the movies are available \rev{as ancillary files of this preprint (see Codes and movies, at the end)}}.}

\section{The system}
\label{sec:system}

\begin{figure}[!htb]
\centering\includegraphics[width=0.9\textwidth]{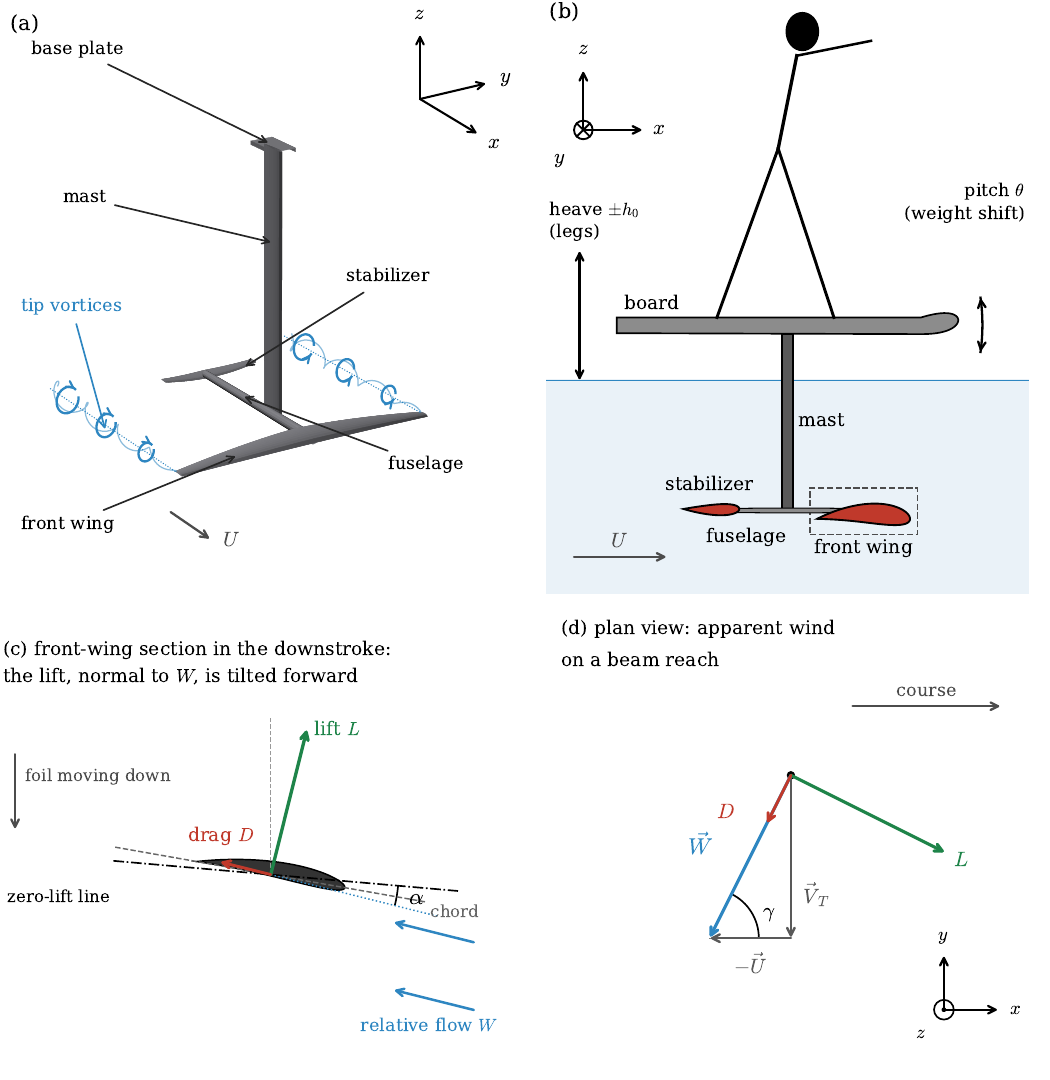}
\caption{\revo{The board--foil assembly (original drawing, dimensions of Table~\ref{tab:data}). (a) The
foil: the mast, bolted under the board, carries through the fuselage the front wing and the stabilizer;
the front wing sheds two counter-rotating tip vortices (blue), which induce the downwash behind it.
(b) Side view in flight: board and foil form a rigid body, which the rider moves up and down with the
legs (heave) and pitches by shifting the weight between the feet. (c) Section of the cambered front
wing (dashed box in (b)) during the downstroke: the water arrives from ahead and from below; the angle
of attack $\alpha$ is measured from the zero-lift line; the lift $L$, normal to the relative flow $W$,
is tilted forward and has a thrust component. (d) Plan view on a beam reach: the apparent wind
$\vec W=\vec V_T-\vec U$\revo{, drawn as the sum of $\vec V_T$ and $-\vec U$,} seen by the parawing, and the lift $L$ and drag $D$ of the wing.}}
\label{fig:foil}
\end{figure}

The foil (Fig.~\ref{fig:foil}) is a rigid assembly bolted under the board: a mast about one metre
long carries a fuselage with the front wing, which produces almost all the lift, and a small rear wing,
the stabilizer. As in an aeroplane, the stabilizer works at a smaller angle of attack than the front
wing and makes the pitch equilibrium stable. There are no moving control surfaces: the rider operates
the wing with the whole board. Shifting the weight towards the back foot pitches board, mast and wings
nose-up and increases the angle of attack $\alpha$ between the chord of the wing and the relative flow;
shifting it forward decreases $\alpha$. Bending and extending the legs moves the whole assembly up and
down. Since the lift grows as $U^2\alpha$ [Eq.~(\ref{eq:lift}) below], at low speed the rider needs a
large angle of attack, and in flight he keeps the lift equal to the weight by reducing $\alpha$ as the
speed increases. Pumping combines the two motions: the wing is pushed down with a larger angle of attack
and lifted with a smaller one, and in the downstroke the lift, normal to the relative flow, is tilted
forward and gives a thrust [Fig.~\ref{fig:foil}(b) and Sec.~\ref{sec:pumping}].

Table~\ref{tab:data} lists the data we use: a rider of 75~kg with 10~kg of equipment, a ``mid-length'' board of
$184\times49$~cm and a high-aspect-ratio front wing of 1180~cm$^2$, both taken from commercial
data sheets~\cite{Starboard,Armstrong}. The rear stabilizer and the mast add a small drag and are
otherwise ignored.

\begin{table}[!htb]
\centering\small
\begin{tabular}{@{}lll@{}}
\toprule
Quantity & Symbol & Value\\
\midrule
total mass (rider + board + rig) & $M$ & 85 kg\\
board length $\times$ width & & $1.84\times0.49$ m\\
waterline length $\times$ width (85 \%) & $L\times B$ & $1.56\times0.42$ m\\
foil area, span, chord & $A$, $b$, $c$ & $0.118$ m$^2$, $1.07$ m, $0.11$ m\\
aspect ratio & $AR=b^2/A$ & 9.6\\
mast length & & 0.95 m\\
parawing area, lift and drag coefficients & $S_W$, $C_L$, $C_D$ & 3.5 m$^2$, 1.0, 0.2\\
true wind (beam reach) & $V_T$ & 5--7 m/s\\
pumping frequency, half amplitude & $f$, $h_0$ & 1 Hz, 0.10 m\\
water and air density & $\rho$, $\rho_a$ & 1025, 1.2 kg/m$^3$\\
\bottomrule
\end{tabular}
\caption{Reference system. Board and foil from commercial data sheets~\cite{Starboard,Armstrong}.}
\label{tab:data}
\end{table}

The horizontal and vertical equations of motion are
\begin{align}
M\dot U &= F_W(U) + T - R_w - R_f - D_p, \label{eq:horiz}\\
\revo{M(g+\ddot z)} &= \revo{\Delta + F_z}\revo{.} \label{eq:vert}
\end{align}
\revo{where $M$ is the mass of rider, board and rig and $U$ the speed of the board along the course, the
$x$ axis of Fig.~\ref{fig:foil}; $F_W(U)$ is the component along the course of the force of the parawing,
Eq.~(\ref{eq:wing}) below; $T$ is the horizontal force of the foil, positive when it is a thrust;
$R_w$ is the wave resistance of the board (Sec.~\ref{sec:waves}); $R_f$ its skin friction, from the ITTC
1957 line~\cite{Molland2011} on a wetted area proportional to the load; and $D_p$ the drag of the mast,
$\tfrac12\rho U^2C_DA$ with $C_DA=15$~cm$^2$. In Eq.~(\ref{eq:vert}), $\Delta$ is \revo{the upward force that the water exerts on the hull, the load for short}, $F_z$ the lift of the foil and $\ddot z$ the vertical acceleration of the centre of mass,
imposed by the pumping as $z=z_d+h_0\sin\omega t$, with $z_d$ the floating position\revo{,
$\omega=2\pi f$ the angular frequency of the pumping, and $z$ upwards}. Equation~(\ref{eq:vert}) is a key point: with $h_0=0.1$~m at 1~Hz, $\ddot z$ reaches
$h_0\omega^2\simeq4$~m/s$^2$, so the load on the water swings by about $\pm40\%$ of the weight. The
initial conditions, a board floating at rest on still water, are given in
\rev{Appendix~\ref{app:coupling}}.}

\revo{The rider holds the parawing in his hands, like a small kite, and sails across the wind. The wing
does not feel the true wind $\vec V_T$, the velocity of the air relative to the water, but the velocity
of the air relative to the board, the apparent wind
\begin{equation}
\vec W=\vec V_T-\vec U ,
\end{equation}
just as a cyclist on a windless day feels a head wind $-\vec U$. On a beam reach, the course at right
angles to the true wind and the usual way to take off, $W^2=V_T^2+U^2$ and $\vec W$ comes from ahead of
the beam at an angle $\gamma$ to the course, with $\tan\gamma=V_T/U$ [Fig.~\ref{fig:foil}(d)]. The lift
of the wing is normal to $\vec W$ and its drag is parallel to it, so the component of the aerodynamic
force along the course is}
\begin{equation}
F_W=\tfrac12\rho_a W^2 S_W\,(C_L\sin\gamma - C_D\cos\gamma)\revo{.}
\label{eq:wing}
\end{equation}
With $V_T=6$~m/s (12~knots), $F_W\simeq 75$--80~N over the whole range of board speeds. This is the
order of magnitude of all the other horizontal forces, which is why the take-off is delicate in
light wind.
\revo{As the board accelerates, $\gamma$ decreases: the apparent wind shifts towards the bow, the lift
tilts backwards and its useful component falls, even though $W$ grows. This is why $F_W$ stays nearly
constant.}

\revo{The physics of the take-off is organized by a few dimensionless numbers, collected in
Table~\ref{tab:numbers} for the four phases discussed below: the Doppler parameter $\tau=U\omega/g$ of the
bobbing board (Sec.~\ref{sec:waves}), the Froude number $Fr_L=U/\sqrt{gL}$ of the hull, the Strouhal number
$St=2fh_0/U$ and the reduced frequency $k_r=\revo{\omega c/2U=}\pi fc/U$ of the pumped foil (Sec.~\ref{sec:pumping}), the
Reynolds number of the foil $Re_c=Uc/\nu$, its depth in chords $d/c$ and its aspect ratio.}

\begin{table}[!htb]
\centering\small
\revo{\begin{tabular}{@{}lcccc@{}}
\toprule
 & start & hump & lift-off & flight\\
 & $U=0.3$ m/s & $U=1.9$ m/s & $U=4.2$ m/s & $U=5$ m/s\\
\midrule
$\tau=U\omega/g$ & 0.19 & 1.2 & 2.7 & 3.2\\
$Fr_L=U/\sqrt{gL}$ & 0.08 & 0.49 & 1.07 & 1.28\\
$St=2fh_0/U$ & 0.67 & 0.11 & 0.05 & 0.04\\
$k_r=\pi fc/U$ & 1.2 & 0.18 & 0.08 & 0.07\\
$Re_c=Uc/\nu$ & $3\times10^4$ & $2\times10^5$ & $4\times10^5$ & $5\times10^5$\\
$d/c$ (foil depth/chord) & 9 & 9 & 9 $\to$ 5.4 & 5.4\\
$AR=b^2/A$ & \multicolumn{4}{c}{9.6}\\
\bottomrule
\end{tabular}}
\caption{\revo{Dimensionless numbers for the reference system (Table~\ref{tab:data}), pumping at
$f=1$~Hz with $h_0=0.1$~m, at four phases of the take-off of Sec.~\ref{sec:emergence}.} \revo{$\tau=U\omega/g$ uses
the angular frequency $\omega=2\pi f$. The depth ratio $d/c$ measures the effect of the free surface on the
foil; it does not enter the two-dimensional vortex model.} \revo{The ``hump'' column is the maximum of the wave
resistance during the take-off (Sec.~\ref{sec:emergence}); it falls below the 2.9~m/s of the steady hump
(Sec.~\ref{sec:waves}) because the foil already carries part of the weight.}}
\label{tab:numbers}
\end{table}

\section{The foil: lift and take-off speed}
\label{sec:foil}

The foil is a wing. At speed $U$ and angle of attack $\alpha$ its lift is
\begin{equation}
F_z=\tfrac12\rho U^2 A\,C_L,\qquad C_L=\frac{2\pi\,AR}{AR+2}\,\alpha ,
\label{eq:lift}
\end{equation}
where \revo{Prandtl's lifting-line factor} $AR/(AR+2)$ accounts for the downwash of the tip vortices of a finite wing\revo{ (\rev{Appendix}~\ref{app:wing})}. \revo{Real foil wings have thick, cambered sections [Fig.~\ref{fig:foil}(c)]. Camber shifts the angle of
zero lift to $\alpha_0\simeq-2f/c$ for a mean line of maximum height $f$, about $-5^\circ$ for the 4--5\%
of low-speed foils~\cite{Katz2001}: a cambered wing gives lift at zero incidence and reaches higher lift
before stalling (beyond about 12--15$^\circ$ the flow can no longer follow the upper surface against the
rising pressure and separates; the lift drops and the drag grows sharply). Here $\alpha$ is measured from
the zero-lift line, so that the wing can be treated as a flat plate; the geometric angle, and with it the
pitch of the board, is about $5^\circ$ smaller.} The lift
is tied to the circulation \revo{around the wing section,
\begin{equation}
\Gamma=\oint_C\vec v\cdot\dd\vec l ,
\end{equation}
the line integral of the fluid velocity along a closed curve $C$ that encloses the section. It is not
zero because the water flows faster over the upper side than under the lower one; its value is fixed
by the Kutta condition, which requires the flow to leave the sharp trailing edge smoothly, and for a
thin section it is $\Gamma=\pi cU\alpha$~\cite{Katz2001}. By} the Kutta--Joukowski theorem,
$F_z=\rho U\Gamma b$\revo{, which with $\Gamma=\pi cU\alpha$ and $A=bc$ gives back the two-dimensional
lift coefficient $2\pi\alpha$, reduced by the finite span as in Eq.~(\ref{eq:lift})}. Equating $F_z$ to the weight gives the take-off speed,
\begin{equation}
U_{\rm to}=\sqrt{\frac{2Mg}{\rho A C_L}}\simeq 4.1\ \mathrm{m/s}\quad(\alpha=9^\circ,\ C_L=0.82).
\label{eq:Uto}
\end{equation}
A manufacturer's catalogue quotes a ``lift speed'' of 5.9 knots, 3.0~m/s, for a larger wing of
1600~cm$^2$~\cite{Levitaz}, in good agreement with Eq.~(\ref{eq:Uto}) for that area and
$C_L\simeq1.2$. Since $F_z\propto U^2$, the foil carries half of the weight at
$U_{\rm to}/\sqrt2\simeq 2.9$~m/s and a quarter at $2$~m/s. Below take-off the board must therefore
cross a range of speeds in which it still sits in the water with most of the weight.

The finite span has a price, the induced drag $D_i=F_z^2/(\tfrac12\rho U^2A\,\pi e AR)$, which is
large at low speed and high lift; with the profile drag it gives the foil a drag of 10--20~N near
take-off.

This is where the waves come in\revo{. A board that sits in the water makes waves in two ways. When it
moves, it pushes the water aside like Lanturlu's finger, and the resulting wave resistance $R_w$ has its
maximum just in this range of speeds, between 2 and 3~m/s, where it is comparable with the pull of the
parawing. When the rider pumps, it bobs like a cork and radiates rings that carry energy away.}

\section{The board as a wave maker}
\label{sec:waves}

\subsection{Lanturlu's finger and the bobbing cork}

On deep water a surface wave of wavenumber $k$ has angular frequency $\omega=\sqrt{gk}$, phase
velocity $c=\sqrt{g/k}$ and group velocity $c_g=c/2$. A body that bobs at frequency $\omega$ emits
waves of wavelength $\lambda=2\pi g/\omega^2$, 1.56~m at 1~Hz, which carry energy away at
$c_g\simeq0.8$~m/s. The energy comes from the work done by the oscillating pressure on the water:
in our model (Sec.~\ref{sec:model}) the board, whose load swings by $\pm40\%$ at 1~Hz, radiates
about 60~W. This is the price of the start: in the first seconds a good part of the work of the
rider's legs goes into waves.

\rev{How much the board radiates depends on the frequency. With the load oscillating by $\pm40\%$, the
model gives 8, 37, 63, 78 and 49~W at 0.5, 0.75, 1, 1.25 and 1.5~Hz, and a few watts above 2~Hz
(Appendix~\ref{app:solutions}, solution~4). The emitted wavelength must be long compared with the
width of the board for the pressure to push the water coherently, and short enough for the waves to
carry energy efficiently. The maximum lies close to the natural heave frequency of the floating board,
$\sqrt{\rho gA_{wp}/M}/2\pi\simeq1.3$~Hz for a waterplane area $A_{wp}\simeq0.6$~m$^2$, lowered towards
1~Hz by the added mass of the water. \rev{The coincidence has a price: pumping at about 1~Hz, riders
drive the board where it loses most energy to the waves, and this energy is lost for propulsion. The
position of the maximum is set by the size of the footprint, not by a resonance of the motion:} in our model the heave is prescribed, so it cannot show whether the motion is also amplified by
resonance; a model in which the board responds freely to the rider's push would be needed for that.}

\begin{figure}[!htb]
\centering\includegraphics[width=\textwidth]{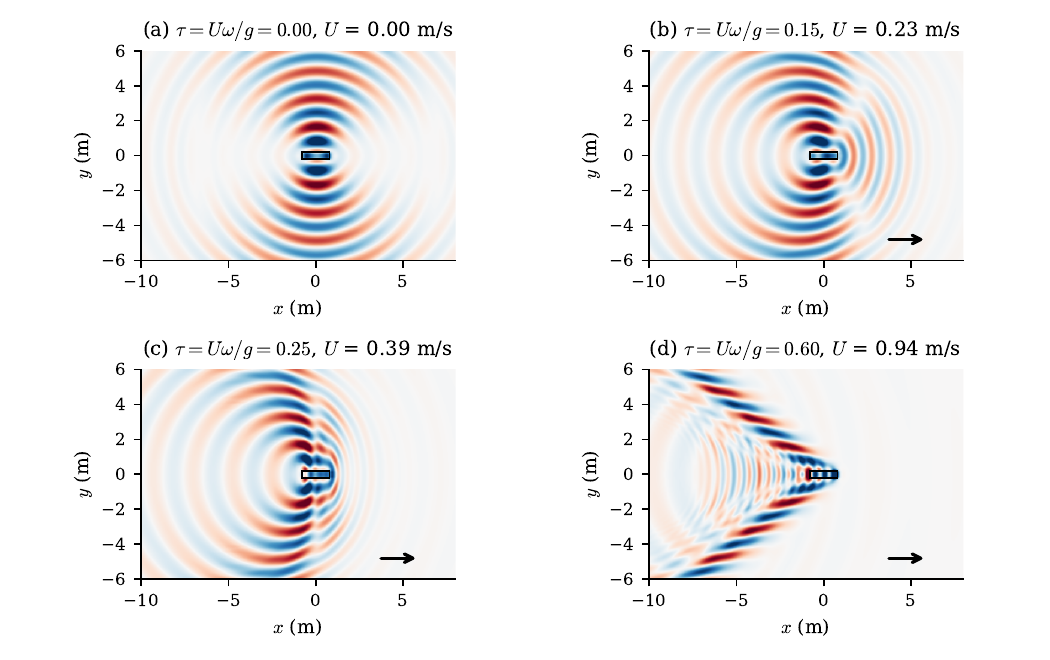}
\caption{Surface elevation (red: crest, blue: trough) around a board whose load oscillates by
$\pm40\%$ at 1~Hz while it moves to the right at constant speed $U$, after 12~s. (a) At rest: ring
waves, the ``bobbing cork''. (b) $\tau<1/4$: the rings are compressed ahead and stretched behind.
(c) $\tau=1/4$: the board moves as fast as the energy of the waves it emits forward. (d)
$\tau>1/4$: no waves ahead; behind, a V-shaped pattern.}
\label{fig:cork}
\end{figure}

Figure~\ref{fig:cork}(a) shows the pattern. The rings are elongated sideways because the board,
1.56~m long, radiates efficiently only perpendicular to its length, where its width (0.42~m) is
small compared with the wavelength\revo{: across the width the pressure is nearly in phase ($kB/2\simeq0.8$),
along the length it is not ($kL/2\simeq3$)}.

\subsection{The moving cork: the Doppler resonance $\tau=1/4$}

When the bobbing board moves at speed $U$, \revo{a wave of wavenumber $\vec k$ and frequency
$\omega_k=\sqrt{gk}$ \rev{in the frame of the water} is seen from the board, by a Galilean change of frame, with the Doppler-shifted
frequency $\omega'=\omega_k-\vec k\cdot\vec U$\rev{. A wave travelling ahead is seen from the board at
$\sqrt{gk}-kU$, and the board can emit it}} only
if this frequency equals its own bobbing frequency $\omega$:
\begin{equation}
\omega=\sqrt{gk}-kU .
\label{eq:doppler}
\end{equation}
\rev{In the frame of the water, then, the waves ahead of the board have a higher frequency and a shorter
wavelength than the rings of the board at rest, as the sound ahead of a moving source; the difference
from sound is that the phase velocity $\omega_k/k$ depends on the wavelength.}
The right-hand side has a maximum $g/4U$ at $k=g/4U^2$, where $\dd\sqrt{gk}/\dd k=U$, i.e., where
the group velocity of the wave equals the speed of the board. Waves ahead of the board therefore
exist only if
\begin{equation}
\tau\equiv\frac{U\omega}{g}<\frac14 .
\label{eq:tau}
\end{equation}
At $\tau=1/4$ the energy emitted forward cannot leave the board, and linear theory predicts a
resonance\revo{, a kinematic one, seen as the disappearance of the waves ahead rather than as a peak of
the resistance}; for $\tau>1/4$ the waves ahead disappear (Fig.~\ref{fig:cork}). The parameter $\tau$ and
its critical value were found in the 1950s in the theory of pulsating sources moving under a free
surface~\cite{Tan1957}; the same resonance has been used to explain large waves radiated by a
moving cyclone. In three dimensions the resonance is weak (the amplitude diverges only
logarithmically), as Fig.~\ref{fig:cork}(c) shows. For the board pumped at 1~Hz it occurs at
$U=g/4\omega\simeq0.4$~m/s: within the first seconds the rider has outrun the waves he makes.
\revo{The rings remain costly well beyond this point: in the take-off of Fig.~\ref{fig:emerge_waves},
between 2.5 and 4~s ($U\simeq0.8$~m/s), the waves absorb about 120~W, against $R_wU\simeq10$~W for the
steady wake and a useful power $F_WU\simeq50$~W of the parawing.} \rev{This power comes from the
rider's legs, which work against the oscillating load, and it is more than the 15--50~W they spend on
the foil before lift-off (Appendix~\ref{app:solutions}, solution~7): at the start, most of the effort of
pumping goes into the waves.}

\subsection{The steady wake and the hump}

At constant load the moving board is Kelvin's problem: a pressure disturbance moving on deep water
leaves behind a wake confined in a wedge of half-angle $\arcsin(1/3)=19.47^\circ$, independent of
speed~\cite{Lamb1932,Newman1977}\revo{; didactic treatments are given in Refs.~\cite{Likar2013,Jagla2025}}. The waves carry energy away, and the board feels a
\emph{wave resistance} $R_w$ such that $R_wU$ equals the power that goes into the wake.

Havelock computed $R_w$ for a pressure distribution $p(x,y)$ moving at speed
$U$~\cite{Havelock1914}. With $k_0=g/U^2$\revo{, $\hat p(\vec k)=\int p(\vec r)e^{-i\vec k\cdot\vec r}\dd^2r$
the Fourier transform of $p$, and $\theta$ the angle between the direction of a wave and the motion},
\begin{equation}
R_w=\frac{k_0^3}{2\pi\rho g}\int_{-\pi/2}^{\pi/2}\big|\hat p\,(k_0\sec\theta,\,k_0\sec^2\theta\sin\theta)\big|^2\sec^5\theta\,\dd\theta .
\label{eq:havelock}
\end{equation}
The essential physics is already in the two-dimensional version\revo{. The moving pressure leaves behind
it a train of waves whose energy travels at half the speed of the board, so that energy must be supplied
continuously, and the waves made by the bow and by the stern interfere. For a uniform pressure $p_0$ on a
strip of length $L$ \revo{and width $B$} this gives (\rev{Appendix}~\ref{app:lamb})}
\begin{equation}
\revo{\frac{R_w}{B}}=\frac{4p_0^2}{\rho g}\,\sin^2\frac{k_0L}{2}\revo{,}
\label{eq:lamb}
\end{equation}
\revo{The resistance} is largest when the stern sits
in the trough of the bow wave, $k_0L=\pi$, i.e., at the Froude number $Fr_L=U/\sqrt{gL}=1/\sqrt\pi
\simeq0.56$. This is the hump that every boat with a displacement hull must cross. Students may
check that\revo{, for a uniform pressure $p_0$ on a rectangle $L\times B$, $R_w/B$ from}
Eq.~(\ref{eq:havelock}) tends to Eq.~(\ref{eq:lamb}) \revo{when $k_0B\gg1$. Our board, with $k_0B\simeq0.5$
near the hump, is far from this limit, which is why its hump falls at $Fr_L\simeq0.7$ rather than 0.56\revo{ (\rev{Appendix}~\ref{app:solutions}, solution~2)}.}

\revo{For our board with the full weight on it, modelled as a rectangle with smoothed edges,
Eq.~(\ref{eq:havelock}) gives a hump of 97~N at 2.9~m/s ($Fr_L=0.73$), and a traditional short board of the
same volume ($145\times66$~cm) a hump of 147~N at 2.3~m/s (Fig.~\ref{fig:havelock}).} Riders
and manufacturers say that mid-length boards ``get on the foil earlier''; Eq.~(\ref{eq:havelock})
gives the reason: at equal volume a longer, narrower board makes smaller waves.

In the real take-off the hump is much lower, because by 2--3~m/s the foil already carries a good part
of the weight, and $R_w\propto\Delta^2$ (Eq.~\ref{eq:havelock} is quadratic in the pressure). The
wake is also narrower than Kelvin's wedge: at $Fr_L\gtrsim0.5$ a hull of finite length cannot excite
the long transverse waves, and the angle of maximum amplitude decreases as $1/Fr_L$, like a Mach
cone~\cite{Rabaud2013}.

\subsection{A time-domain model}
\label{sec:model}

During the take-off speed and load change continuously, and Eq.~(\ref{eq:havelock}) no longer applies.
A simple time-domain model follows directly from linear theory. Write the surface elevation as a
sum of Fourier components $\eta(\vec x,t)=\sum_{\vec k}H_{\vec k}(t)\,e^{i\vec k\cdot\vec x}$. On deep
water each component is a harmonic oscillator forced by the pressure under the board,
\begin{equation}
\ddot H_{\vec k}+gk\,H_{\vec k}=-\frac{k}{\rho}\,\hat p_{\vec k}(t),\qquad
\hat p_{\vec k}(t)=\Delta(t)\,S(\vec k)\,e^{-ik_xX(t)},
\label{eq:oscill}
\end{equation}
where $X(t)$ is the position of the board and $S$ the Fourier transform of its footprint, normalized to
unit load. \revo{The oscillators are integrated exactly over each time step, and the wave resistance
and the radiated power follow from the pressure and the slope of the surface (\rev{Appendix}~\ref{app:waves}). The model runs at about real time on a laptop, reproduces Havelock's result
within 0.1~N at constant speed, and with an oscillating load gives the patterns of Fig.~\ref{fig:cork}.}

\section{Pumping the foil}
\label{sec:pumping}

\subsection{The Knoller--Betz effect}

When the rider pumps, the foil moves up and down with velocity $\dot z$. In the frame of the foil the
water arrives inclined by $\varphi=\arctan(-\dot z/U)$\revo{, from below in the downstroke and from above
in the upstroke [Fig.~\ref{fig:foil}(c)]}, and the lift, perpendicular to the relative flow,
is tilted forward when the foil goes down and backward when it goes up. With the drag $D$:
\begin{equation}
T=L\sin\varphi-D\cos\varphi,\qquad F_z=L\cos\varphi+D\sin\varphi .
\label{eq:KB}
\end{equation}
If the rider keeps the angle of attack positive, the forward tilt during the downstroke, when the lift
is largest, wins, and the mean thrust is positive. This is the mechanism found by
Knoller~\cite{Knoller1909} and Betz~\cite{Betz1912} for flapping wings, and used by birds and fish\revo{;
an accessible account of how fish exploit it, with the robotic tuna built to test it, is given in
Ref.~\cite{Triantafyllou1995}}.
The rider pays with the power $P=-\langle F_z\dot z\rangle$, and the relevant parameter is the Strouhal
number $St=2fh_0/U$; swimming and flying animals cruise at $0.2<St<0.4$, where the efficiency of
flapping is highest~\cite{Taylor2003}.
\rev{For small angles the mean thrust follows in one line. With $h=h_0\sin\omega t$ and an angle of attack
$\alpha=\alpha_m-\alpha_a\cos\omega t$, smaller on the way up, the inclination of the flow is
$\varphi\simeq-\dot h/U=-\pi St\cos\omega t$. Inserting $L=\tfrac12\rho U^2A\,\kappa\,2\pi\alpha$, with
$\kappa=AR/(AR+2)$, into Eq.~(\ref{eq:KB}), only the product of the two $\cos\omega t$ terms survives the
average over a cycle:
\begin{equation}
\bar T=\frac{\pi^2}{2}\,\kappa\,\rho U^2A\,\alpha_a\,St-\bar D,\qquad
P=(\bar T+\bar D)\,U .
\label{eq:Tqs}
\end{equation}
The thrust needs both oscillations, the heave and the variation of the angle of attack: with
$\alpha_a=0$ it vanishes at first order. The efficiency $\bar TU/P=1-\bar DU/P$ is limited only by the
drag (Appendix~\ref{app:solutions}, solution~3).} A minimal dynamical model of pump foiling,
with no board in the water, has been studied recently~\cite{Yim2026}. It describes rider, board and
foil with three degrees of freedom (surge, heave and pitch) and quasi-steady forces, without wind; the
rider pumps with a sinusoidal force, and a stable pumped motion is found at about 3.5~m/s with angles of
attack between $0^\circ$ and $5^\circ$, for frequencies between about 0.3 and 1.7~Hz. That regime
corresponds to the last column of Table~\ref{tab:numbers}, where $k_r<0.1$ and the quasi-steady
description is adequate, consistent with the small effect of added mass found in Ref.~\cite{Yim2026}.
\revo{An earlier simplified model of a pumped hydrofoil reduces it to a forced linear
oscillator~\cite{Rozhdestvensky2023}.} The take-off, which neither model addresses, is the opposite regime:
low speed, large $St$ and $k_r$, a hull in the water and a parawing in the air. The studies are therefore
complementary.

\subsection{Unsteady lift and the vortex wake}

Equation~(\ref{eq:KB}) is quasi-steady: it assumes that the lift follows the angle of attack
instantly. In reality, every change of the circulation $\Gamma$ around the foil is accompanied, by
Kelvin's circulation theorem, by a vortex of opposite strength released at the trailing edge, and
the vortex in turn reduces the lift until it has moved away. After an impulsive start the lift
reaches half its final value immediately and 90\% only after the foil has travelled about \rev{a dozen}
half-chords (Wagner~\cite{Wagner1925}); for periodic motion the lift is reduced and delayed by
Theodorsen's function~\cite{Theodorsen1935}, and the mean thrust of a plunging plate was given by
Garrick~\cite{Garrick1936}. The relevant parameter is the reduced frequency $k_r=\pi fc/U$. In flight
($U=5$~m/s) $k_r\simeq0.07$ and the quasi-steady picture is fair; during the start ($U\simeq1$--2~m/s)
$k_r=0.2$--0.4 and the delay is substantial.

We describe the foil with the simplest unsteady model, a two-dimensional discrete-vortex
(lumped-vortex) method~\cite{Katz2001}: the plate is divided into ten panels, each with a bound vortex at
its quarter point\revo{ and a collocation point at its three-quarter point, where the flow is tangent to the
plate (this enforces the Kutta condition)}; at every time step\revo{, $\delta t=5.6$~ms (the same $\delta t$ is used throughout),} a new vortex is
released at the trailing edge, with a strength fixed by Kelvin's theorem, and all the wake vortices move
with the velocity induced by the others\revo{; vortices more than 40 chords behind the foil are frozen}. The
force follows from the time derivative of the impulse of the whole vortex
system, $\vec F=-\rho\,\frac{\dd}{\dd t}\sum_j\Gamma_j\revo{(z_j,-x_j)}$ (\revo{\rev{Appendix}~\ref{app:vortices}}).
The method reproduces Wagner's function and Garrick's thrust to within a few per cent
(\revo{Fig.~\ref{fig:valid}}). \revo{In the take-off} the 2D force is multiplied by the span and by \revo{the finite-span factor}
$AR/(AR+2)$ \revo{of Eq.~(\ref{eq:lift})}, and profile and induced drag are added.

\begin{figure}[!htb]
\centering\includegraphics[width=\textwidth]{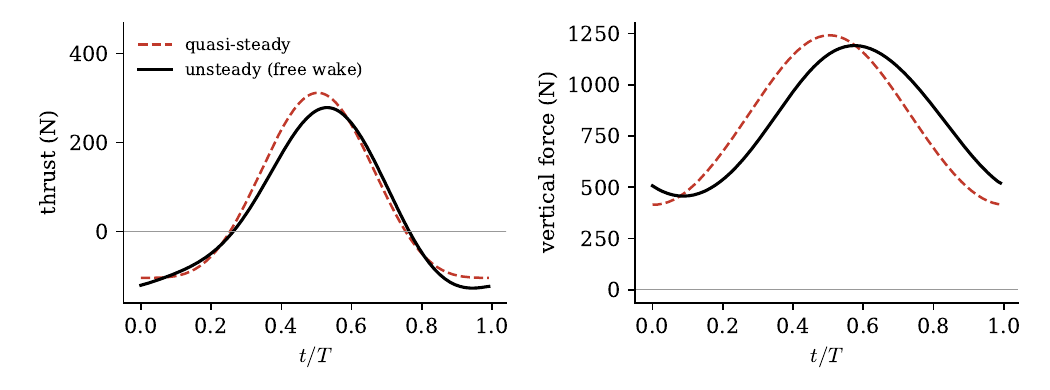}
\caption{One pumping cycle in flight ($U=4.5$~m/s, $f=1.2$~Hz, $2h_0=30$~cm, angle of attack
$6^\circ\pm3^\circ$): thrust and vertical force of the foil, quasi-steady (dashed) and with the free
vortex wake (solid)\rev{, over one period $1/f\simeq0.83$~s}. Inviscid forces, 2D times span\revo{, without the finite-span factor; the
difference between the two curves is the unsteady (Wagner--Theodorsen) effect, not a numerical one}.
\rev{Mean thrust: 52~N quasi-steady and 40~N unsteady; Eq.~(\ref{eq:Tqs}) with $\kappa=1$ and $\bar D=0$ gives
51~N. The peaks are much larger than the means because the thrust changes sign twice per cycle.}}
\label{fig:cycle}
\end{figure}

Figure~\ref{fig:cycle} compares the two descriptions for a typical cycle in flight. The mean lift is
the same, but the unsteady thrust is lower and delayed: 40~N instead of 52~N. The wake makes the
mechanism visible (\revo{Fig.~\ref{fig:wake} and Movie~\rev{2}}). At the low Strouhal number of cruising ($St\simeq0.08$) it is a
wavy sheet of alternating vorticity; in vigorous pumping \rev{below the take-off speed} ($St\simeq0.23$) the sheet rolls up
into distinct vortices, clockwise below and anticlockwise above, that induce a jet behind the foil: the
reverse von K\'arm\'an street, the signature of thrust\revo{~\cite{Triantafyllou1995}}.
\revo{Each pair of opposite vortices is a vortex dipole, which carries a momentum $\rho\Gamma d$ per unit
span, $d$ being the distance between the rows. The foil, which by Kelvin's theorem cannot shed net
circulation, releases one pair per cycle, and the thrust is the rate at which it gives momentum to the
wake, $\langle T\rangle/b\simeq\rho\Gamma df$, within 5--10\% of the computed value (\rev{Appendix}~\ref{app:solutions}).}

\section{The emergence}
\label{sec:emergence}

\begin{figure}[!htb]
\centering\includegraphics[width=\textwidth]{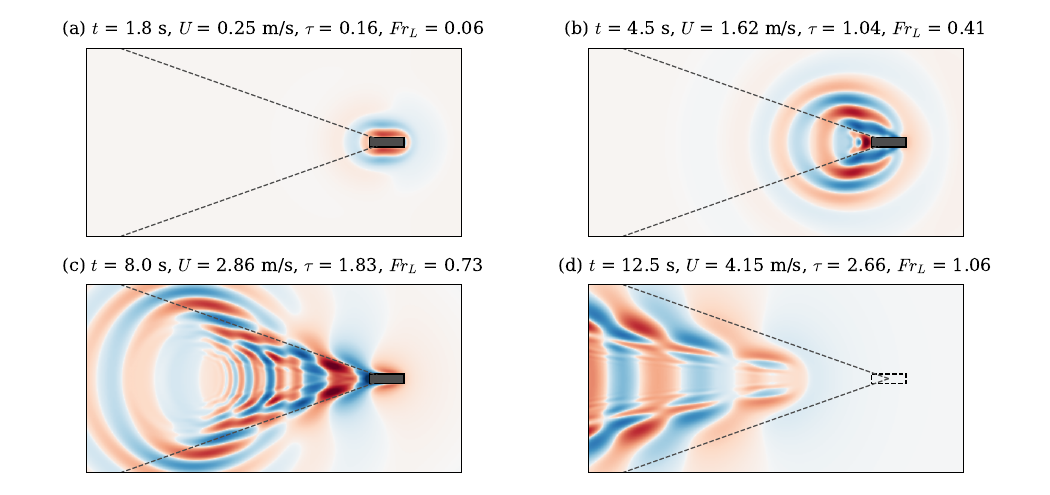}\\[2pt]
\includegraphics[width=\textwidth]{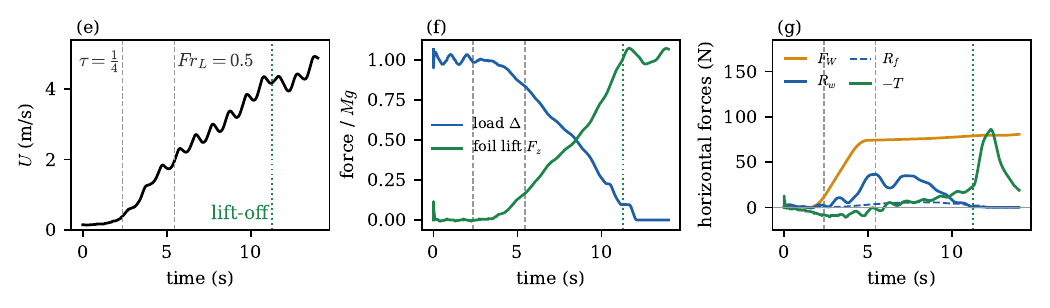}
\caption{\revo{Take-off in a 6~m/s wind with pumping at 1~Hz, $h_0=0.1$~m. (a)--(d) The water surface in the
frame of the board, which moves to the right (\revo{elevation $\eta$ on a signed square-root colour scale, $\mathrm{sign}(\eta)\sqrt{|\eta|/\eta_s}$, with $\eta_s$ half the typical maximum, about 10~cm (the depression under the board), red up and blue down}; dashed lines: Kelvin angle).
(a) The bobbing cork. (b) Beyond $\tau=1/4$: no waves ahead. (c) Near the hump: a wake narrower than
Kelvin's wedge. (d) After lift-off: the board (dashed) no longer touches the water. (e) Speed of the board, (f) load on
the water and foil lift, (g) horizontal forces; means over one pumping cycle, with vertical lines at
$\tau=1/4$, $Fr_L=0.5$ and lift-off.}}
\label{fig:emerge_waves}\label{fig:emerge_forces}
\end{figure}

We now combine the pieces: Eq.~(\ref{eq:horiz}) is integrated with the wave resistance from the
time-domain model\revo{ and} the foil forces from the vortex model\revo{; the load on the water is
$\Delta=\max[0,M(g+\ddot z)-F_z]$. The depth of the foil does not enter the two-dimensional vortex model,
and the small effect of the free surface on the foil is neglected (\rev{Appendix}~\ref{app:coupling})}. The rider starts almost at rest, bobbing the board with an amplitude that grows
to $h_0=0.1$~m in 2~s, powers up the parawing between 1.5 and 4~s, keeps the mean angle of attack of the
foil at $9^\circ$ (with $\pm3^\circ$ of pumping)\revo{ by pitching the whole board}, and after lift-off trims it so that the mean lift
equals the weight. \rev{The integration starts from a board floating at rest on still water, with a small
drift speed $U_0=0.15$~m/s that avoids the singularity of the quasi-steady terms at $U=0$; lift-off is
defined as the instant at which the mean lift of the foil over the last pumping cycle equals the
weight. Both choices enter the times quoted below.} \revo{Figure~\ref{fig:emerge_waves} shows} a take-off in a 6~m/s wind; the
\revo{Movie~\rev{1}} shows the whole sequence.

The phases of Sec.~\ref{sec:intro} appear in order. In the first two seconds the board is a cork that
emits rings, and the rider crosses $\tau=1/4$ at 2~s. \revo{The sequence of
Fig.~\ref{fig:emerge_waves} is the water analogue of a source crossing the sound barrier: below
$\tau=1/4$ the rings run ahead of the board, above it they are confined behind it. Unlike a Mach cone,
however, Kelvin's wedge does not close as the speed grows, because water waves are dispersive; only the
region of largest amplitude narrows, as $1/Fr_L$.} With the parawing powered, the board accelerates;
around 5~s, at $U\simeq1.9$~m/s and $Fr_L\simeq0.5$, the wave resistance has its maximum, about 40~N,
far below the 97~N of \revo{the steady hump}, mainly because the foil already carries part of the
weight. From then on the load is transferred steadily from the
water to the foil, and the board lifts off at 11.3~s and 4.2~m/s, close to the estimate of
Eq.~(\ref{eq:Uto}). Rising to its flying height the foil climbs, its lift is tilted backward, and for a
second it needs most of the parawing pull.

\revo{Panel (g)} of Fig.~\ref{fig:emerge_forces} shows the role of pumping. Between 2 and 5~s, when the
speed is low and the Strouhal number high, the foil gives a net thrust of up to 20~N: this is the
rhythmic motion that riders use to get going. The pumping makes the load on the board oscillate by
$\pm40\%$, but it does not reduce its wave resistance appreciably; the gain comes from the foil, not
from the hull.

\begin{figure}[!htb]
\centering\includegraphics[width=0.55\textwidth]{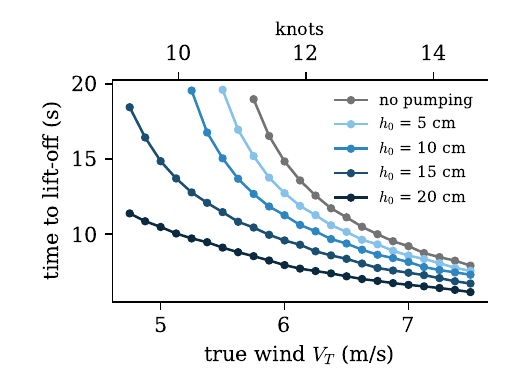}
\caption{Time to lift-off as a function of the true wind, without pumping and with four pumping
amplitudes at 1~Hz (\revo{5 amplitudes $\times$ 23 winds, 4.75--7.5~m/s,} 115 runs\revo{, with the post-stall correction described in the text}). Missing points:
no lift-off within 20~s\revo{; one deterministic run per point}.}
\label{fig:sweep}
\end{figure}

Without the parawing, pumping alone brings the board to only 1.1--1.4~m/s ($h_0=0.10$--0.15~m), well
below the hump: the parawing is the engine of the start. Figure~\ref{fig:sweep} repeats the simulation
for winds between 5 and 7~m/s. Without pumping the board needs at least 5.75~m/s of wind (11 knots). Up to $h_0=10$~cm each 5~cm of
pumping amplitude is worth about 0.25~m/s of wind: the threshold drops to 5.5 and 5.25~m/s. Larger
amplitudes help much more: with $h_0=15$ and 20~cm the board takes off even at 4.75~m/s, in 18 and 11~s. \rev{These thresholds depend little on the details of the model: they do not change when the time
step is halved or the \rev{post-stall coefficient} is changed, and a 30\% larger hull friction or a doubled mast drag
raises them by 0.1--0.25~m/s without changing the gain due to pumping (Appendix~\ref{app:robust}).}
\revo{At low speed the pumping tilts the relative flow so much that the foil stalls for 15--30\% of the
time before lift-off; beyond $12^\circ$, with a smooth transition over $4^\circ$ and no hysteresis, its forces are therefore replaced by those of a stalled flat plate,
with a normal force $C_N=1.8\sin\alpha$ (\rev{Appendix}~\ref{app:wing}). The stalled foil still gives
thrust, like a paddle, and the minimum winds do not change with $C_N=1.2\sin\alpha$ or without any stall
correction.}

\rev{Two points need more care. The first is how close to stall the rider works. With a mean angle of
attack of $9^\circ$, the $\pm3^\circ$ of the pumping reach the stall angle in every cycle. A real wing
stalls abruptly and reattaches only at a smaller angle; if the foil, once stalled, reattaches only at
$8^\circ$, it stays stalled most of the time, and moderate pumping no longer helps: with and without
$h_0=10$~cm the board needs 6.25~m/s, while vigorous pumping ($h_0=20$~cm) still brings the threshold
down to 5.75~m/s. A rider who works $1^\circ$ further from stall, at $8^\circ$, loses some lift and the
thresholds rise to 6.0 and 5.5~m/s, but the hysteresis then has no effect, and the gain of 0.5~m/s for
$h_0=10$~cm is recovered. The gain due to pumping is therefore a property of a foil kept just below
stall, which is what riders learn in practice.

The second is the finite-span factor $AR/(AR+2)$, which the model also applies to the unsteady part of
the foil force. This is justified at small reduced frequency ($k_r<0.2$, above 2~m/s), but not in the
first seconds, when $k_r\simeq0.2$--1 and pumping is most useful. In the opposite limit, with no
reduction at all of the part of the force that differs from the quasi-steady one, the times to lift-off
change by less than 0.3~s and the thresholds are 5.75, 5.5 and 4.75~m/s for $h_0=0$, 10 and 20~cm. The
gain of moderate pumping thus lies between 0.25 and 0.5~m/s, and that of vigorous pumping is unchanged
(Appendix~\ref{app:robust}).}
A few tenths of a metre per second of wind are the difference between
foiling and swimming, as every rider knows.

\rev{\subsection{Taking off and staying up}
\label{sec:stayup}

Out of the water the wave resistance and the friction of the hull disappear, and the parawing has to
overcome only the drag of foil and mast. This drag has a minimum, about 48~N, near the take-off speed,
where the induced drag, which falls as $1/U^2$, equals the profile and mast drag, which grow as $U^2$
(Appendix~\ref{app:flight}). In a 6~m/s wind the board accelerates after lift-off to about twice the
take-off speed. More interesting is the converse: once flying, the board can stay up in a wind of only
4.55~m/s (8.8~knots), well below the 5.75~m/s (11~knots) it needs to take off without pumping. There is
a range of winds, about 1.2~m/s wide, in which a rider who is flying can go on flying, but a rider who
falls cannot take off again without pumping hard. Riders report the same: with a light-wind setup, a
parawing that flies at 6--8~knots needs about 10~knots to take off~\cite{Sroka2026}. The difficulty is
the emergence, not the flight. Our simulation of the take-off stops shortly after lift-off, with the
speed capped at 5.5~m/s.}

\section{Limitations and suggestions for student projects}
\label{sec:projects}

The models are deliberately simple\revo{, and each simplification is discussed in elementary terms in
\rev{Appendix}~\ref{app:approx}. The board is replaced by the pressure it exerts on the water, and the
waves are linear: spray, breaking, the dynamic lift of a planing hull and the slamming of the board at the
top of a vigorous stroke are left out. The foil is a two-dimensional, inviscid section, corrected for the
finite span by Prandtl's factor, also applied to the unsteady force; stall enters only through the
flat-plate correction of Sec.~\ref{sec:emergence}, and dynamic stall is not included. The free surface does
not act on the foil, a good approximation at the flying depth, where towing-tank measurements give a loss
of lift of about 2\%~\cite{Martinez2026}. The pumping is prescribed, not optimized, and the pitch of the
board is limited to $\pm20^\circ$.} \rev{Two limits deserve a remark. The board sinks about 13~cm at rest
and is pumped by $\pm10$~cm, so the amplitude of its motion is comparable with its draft; the wave slopes
stay small ($ak\simeq0.2$), but a footprint of fixed size, with the slamming at the top of each stroke
left out, is a cruder description of the hull at this amplitude than at small ones. And since the heave
is prescribed, the model says where the effort of the rider goes, not how the board would respond to
it.} The absolute values of the forces should be read as estimates; the
trends with $\tau$, $Fr_L$ and $St$ are robust.

\revo{Possible projects, in order of difficulty (projects 4--7 use the codes; solutions in
\rev{Appendix}~\ref{app:solutions}):
\begin{enumerate}
\item derive Eq.~(\ref{eq:tau}) and the Kelvin angle; estimate $\tau$ for a paddling duck and a pumping rider;
\item show that Eq.~(\ref{eq:havelock}) tends to Eq.~(\ref{eq:lamb}) for $k_0B\gg1$; find the hump of a canoe and a kayak;
\item from Eq.~(\ref{eq:KB}), find the quasi-steady thrust and efficiency of pumping versus $St$;
\item with the wave code \revo{(\texttt{waves\_validation.py})}, find the frequency at which a bobbing board radiates most;
\item with the vortex code \revo{(\texttt{uvlm\_run.py})}, find the $St$ at which the wake becomes a reverse von K\'arm\'an street;
\item with the vortex code \revo{(\texttt{wake\_momentum.py})}, compare the thrust with the momentum of the vortex pairs of the wake;
\item with the coupled code \revo{(\texttt{takeoff\_run.py})}, find the pumping that minimizes the wind needed to take off.
\end{enumerate}
\revo{The two key phenomena can also be shown in a teaching laboratory: a float bobbed by hand while it
is towed along a tank shows the waves ahead disappearing beyond $\tau=1/4$, and a small plate heaved in
a water channel shows the reverse von K\'arm\'an street with dye.} \revo{Simple experiments with floats and
wave packets in a channel, and an elementary discussion of the wave resistance and of the hull speed,
can be found in the magazine \emph{Kvant}, freely available online~\cite{Sokolov1999,Krylov2013}; the
forces of a flapping bird and the flow over its wing have been measured in teaching
experiments~\cite{Mihail2008,Williams2022}.}}

\section{Conclusions}

The take-off of a parawing foil board, a few seconds of a modern water sport, contains a remarkably
complete course of classical fluid dynamics: the waves of a bobbing body and their Doppler resonance,
Kelvin's wake and the wave-resistance hump, lift and circulation, the Knoller--Betz propulsion of a
flapping wing, the unsteady lift of Wagner and Theodorsen, the vortex street of a swimming fish\revo{, all
within reach of back-of-the-envelope estimates and of two short codes.} The result answers a question that every beginner
asks on the beach: why the board, even when pulled by its parawing, stays stuck in the water in light wind, and why pumping helps.

\rev{The simulations add two results that riders know from experience. Pumping lowers the wind needed
to take off, by 0.25--0.5~m/s with an amplitude of 10~cm and by at least 1~m/s with 20~cm, provided the
foil is kept just below stall;
and a board that is flying can stay up in a wind about 1.2~m/s lighter than the one it needs to
take off.}

\revo{Two familiar images may help students. The floating board pumped near its heave frequency \rev{recalls} a child
on a swing driven from the seated position~\cite{CaseSwanson1990}, rather than pumped
parametrically while standing~\cite{Case1996}\rev{; in our model the analogy concerns only the timing of the effort: near its heave frequency the
board also loses most energy to the waves, and a resonant amplification of the motion would need a
freely responding board}. And the take-off resembles a flamingo leaving a lake: the
bird runs on the water, its feet pushing it forward and carrying part of its weight, while its flapping
wings give a lift that grows with speed until the feet leave the surface. On the board the parawing
gives the push, the hull carries the rest of the weight, and the foil, flapped by the rider's legs, plays
the role of the flamingo's wings. \rev{Legs and wings exchange their roles: the flamingo pushes itself
forward with its legs and flaps its wings to lift itself, while the rider is pulled forward by a wing
held in his hands and flaps the foil with his legs.}}

\appendix
\section{The time-domain wave model}
\label{app:waves}

Each mode of Eq.~(\ref{eq:oscill}) is written in terms of the two complex amplitudes
\revo{$q_\pm=\dot H\mp i\omega_kH$}, $\omega_k=\sqrt{gk}$, which obey \revo{$\dot q_\pm=\mp i\omega_k q_\pm+F_{\vec k}(t)$}.
Over a step $\delta t$ the load and the speed are kept constant, so that the forcing varies as
$F_{\vec k}e^{-ik_xU s}$ and the step can be integrated exactly:
\begin{equation}
q_\pm(t+\delta t)=q_\pm e^{\mp i\omega_k\delta t}
+F_{\vec k}\,\frac{e^{-ik_xU\delta t}-e^{\mp i\omega_k\delta t}}{\pm i\omega_k-ik_xU} .
\end{equation}
The Doppler phase is thus treated without error, and the time step (1/180~s) is set only by the motion of
the board. The pressure footprint is a rectangle $L\times B$ smoothed with Gaussians of widths 0.15~m and
0.08~m; its transform is analytic. \revo{The wave resistance and the power radiated into the waves are
\begin{equation}
R_w=\int p\,\frac{\partial\eta}{\partial x}\,\dd x\,\dd y,\qquad
P_w=-\int p\,\frac{\partial\eta}{\partial t}\,\dd x\,\dd y ;
\label{eq:RP}
\end{equation}
\rev{both integrals are evaluated in Fourier space by Parseval's theorem.} For steady motion $P_w=R_wU$, while with a pumped load $P_w$ also contains the work of the bobbing cork.
With $3\times10^5$ modes the model runs at about real time on a laptop; at constant speed it reproduces
Havelock's result within 0.1~N (circles in Fig.~\ref{fig:havelock}).} The computation starts from the hydrostatic depression of the board at rest\revo{, i.e.,
$H_{\vec k}(0)=-\hat p_{\vec k}(0)/\rho g$ and $\dot H_{\vec k}(0)=0$ for every mode}. The domain
($64\times24$~m, spacing 0.05~m) is periodic; it is long enough that the board does not meet its own waves
during the take-off.

\subsection{\revo{Coupling of the models and initial conditions}}
\label{app:coupling}

\revo{At every time step $\delta t=5.6$~ms\revo{ (the same symbol $\delta t$ is used for the time step throughout)} the coupled code (\texttt{takeoff\_run.py}) (i)~sets the prescribed
heave and pitch of the board; (ii)~advances the vortex model of the foil, whose force, multiplied by the
span and by $AR/(AR+2)$, with profile and induced drag added, gives $T$ and $F_z$; (iii)~computes the load
on the water, $\Delta=\max[0,M(g+\ddot z)-F_z]$, so that the water can push the hull up but never pull it
down; (iv)~advances the wave model with this load and obtains $R_w$; (v)~adds the friction $R_f$ (ITTC
1957 line, wetted area proportional to $\Delta$), the mast drag $D_p$ and the pull $F_W$ of the parawing,
and advances $U$ with Eq.~(\ref{eq:horiz}). Lift-off is the instant at which the mean lift over the last
pumping cycle equals the weight; the board then rises smoothly in about 0.35~s to its flying height, the
load on the water fades out, and the mean angle of attack relaxes to the value at which the mean lift
equals the weight.

The two models are coupled only through the load: the waves made by the board do not act on the foil, and
the foil does not make waves. The depth of the foil (from $d/c=9$ at rest to 5.4 in flight) does not enter
the two-dimensional vortex model, which assumes an unbounded fluid; the effect of the free surface, a loss
of lift of 0.5--2\%~\cite{Martinez2026}, is not applied. Both simplifications are discussed in
Sec.~\ref{app:approx}.}

\revo{\emph{Initial conditions.} The integration of Eqs.~(\ref{eq:horiz})--(\ref{eq:vert})
starts at $t=0$ from a board floating at rest on still water: $z(0)=z_d$, $\dot z(0)=0$, and a small drift
speed $U(0)=U_0=0.15$~m/s, which avoids the singularity of the quasi-steady terms at $U=0$. The free
surface starts from the hydrostatic depression under the board, as above, and the foil has no wake. The
pumping amplitude grows linearly from 0 to $h_0$ in the first 2~s, so that $z$ and $\dot z$ are continuous
at $t=0$. Only the heave is prescribed: the load $\Delta$ also contains the lift of the foil, which grows
with speed, so it is not a pure sinusoid, and it vanishes when the board leaves the water.}

\subsection{\revo{The wave resistance of a strip}}
\label{app:lamb}

\begin{figure}[!htb]
\centering\includegraphics[width=0.55\textwidth]{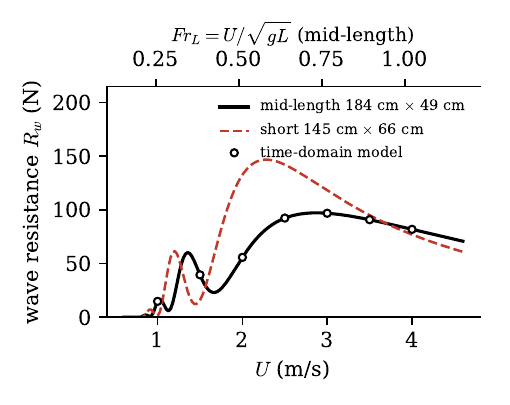}
\caption{\revo{Steady wave resistance of a board carrying the whole weight, from
Eq.~(\ref{eq:havelock}): mid-length board of Table~\ref{tab:data} (solid) and a short board of the
same volume (dashed). Circles: time-domain model.}}
\label{fig:havelock}
\end{figure}

\revo{The two-dimensional result, Eq.~(\ref{eq:lamb}), can be worked out in three steps.
(i)~A line load $P$ (force per unit width) moving at speed $U$ leaves behind it a steady train of waves
that travel with it, so that their phase velocity is $U$ and their wavenumber is $k_0=g/U^2$; its
amplitude is $a_1=2k_0P/\rho g$~\cite{Lamb1932}.
(ii)~The train grows in length at rate $U$, but its energy $E=\tfrac12\rho ga^2$ per unit area travels at
the group velocity $c_g=U/2$. The source must therefore supply the power $E(U-c_g)=EU/2$, which equals
$R_wU$:
\begin{equation}
R_w=\tfrac14\rho g\,a^2 .
\end{equation}
(iii)~A uniform pressure $p_0$ on a strip of length $L$ is a row of line loads $p_0\,\dd\xi$, each
emitting the same wave with phase $k_0\xi$. Their sum has amplitude
\begin{equation}
a=\frac{2k_0p_0}{\rho g}\Big|\int_0^Le^{ik_0\xi}\dd\xi\Big|=\frac{4p_0}{\rho g}\Big|\sin\frac{k_0L}{2}\Big| ,
\end{equation}
which gives Eq.~(\ref{eq:lamb}). The same result follows from Eq.~(\ref{eq:havelock}) in the limit of a
wide patch (solution~2 in Sec.~\ref{app:solutions}).

Figure~\ref{fig:havelock} shows Eq.~(\ref{eq:havelock}) for our board with the full weight on it,
modelled as a rectangle with smoothed edges, and for a traditional short board of the same volume. The
secondary maxima at low speed depend on the shape assumed for the pressure and should not be taken
literally.}

\section{The discrete-vortex model of the foil}
\label{app:vortices}

\begin{figure}[!htb]
\centering\includegraphics[width=\textwidth]{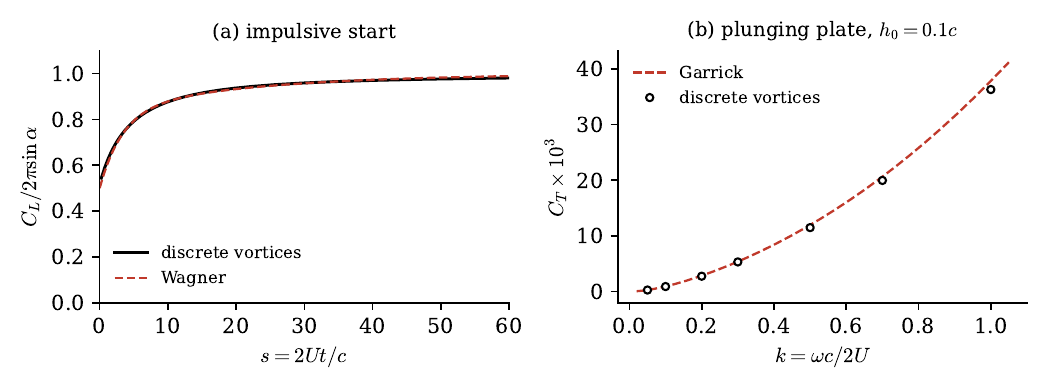}
\caption{Validation of the discrete-vortex model. (a) Lift after an impulsive start at $\alpha=5^\circ$,
compared with Wagner's function. (b) Mean thrust of a plunging plate compared with Garrick's theory.}
\label{fig:valid}
\end{figure}

The foil is a flat plate of chord $c$ moving \revo{in the vertical $(x,z)$ plane} towards $-x$ with speed $U(t)$, heave $h(t)$ and pitch
$\theta(t)$ about its quarter chord. It is divided into $N=10$ panels with a bound vortex $\Gamma_i$ at
the quarter point and a collocation point at the three-quarter point of each panel, where the normal
velocity of the fluid equals that of the plate~\cite{Katz2001}. At every step a new vortex is placed just
behind the trailing edge; the $N+1$ unknown circulations follow from the $N$ boundary conditions and
from Kelvin's theorem, $\sum_i\Gamma_i+\sum_j\Gamma_j^{\rm wake}=0$. The wake vortices are then moved with
the velocity induced by all the vortices (with a smoothing radius of 1~cm)\revo{; the new vortex is placed
behind the trailing edge at a distance $0.3\,v_{\rm TE}\,\delta t$, with $v_{\rm TE}$ the velocity of the
edge relative to the water (but not less than $0.1U$), and its influence on the plate is smoothed over a
quarter of a panel. These two choices keep the shedding regular at low speed and large heave, where the
plate moves almost vertically and a vortex placed too close to the edge would induce spurious
velocities}. The force is
\begin{equation}
\vec F=-\rho\frac{\dd}{\dd t}\sum_{\rm all}\Gamma_j\,\revo{(z_j,-x_j)},
\end{equation}
which includes lift, induced thrust and leading-edge suction without separate assumptions; the
pitching moment, needed for the power, is obtained from the unsteady Bernoulli equation on the panels.
Wake vortices more than 40 chords behind the foil are frozen. Figure~\ref{fig:valid} compares the method
with Wagner's function~\cite{Wagner1925} (Jones' approximation) and with Garrick's thrust of a plunging
plate~\cite{Garrick1936}.

\begin{figure}[!htb]
\centering\includegraphics[width=\textwidth]{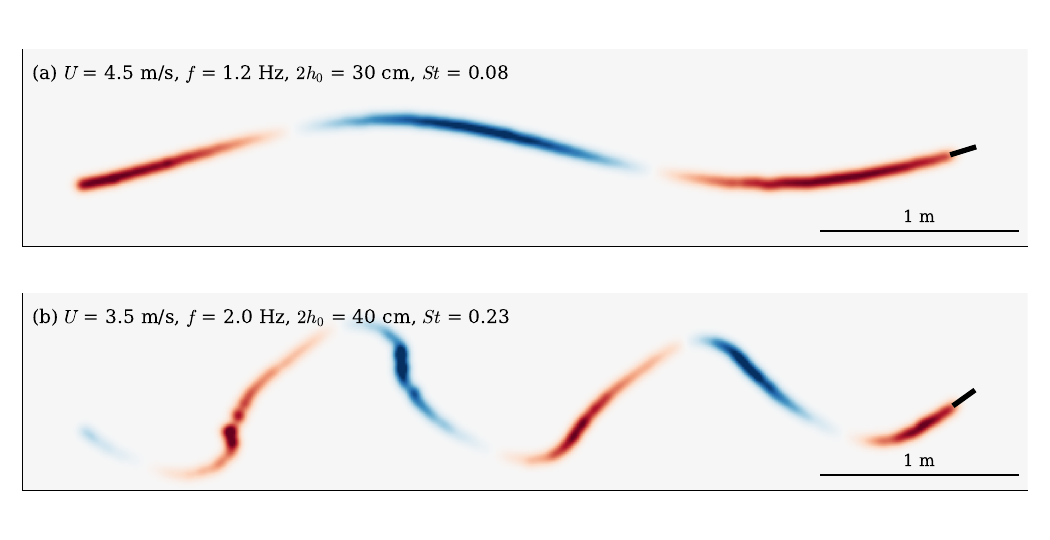}
\caption{\revo{Vorticity in the wake of the pumped foil (red: anticlockwise, blue: clockwise), after 5~s;
the foil moves to the right. (a) Cruising, $St=0.08$: a wavy sheet. (b) Vigorous pumping \rev{below the take-off speed},
$St=0.23$: the sheet rolls up into a reverse von K\'arm\'an street.}}
\label{fig:wake}
\end{figure}

\revo{Figure~\ref{fig:wake} shows the wake of the pumped foil, as described in Sec.~\ref{sec:pumping}; the
supplementary \revo{Movie~\rev{2}} follows its formation.}

\section{The approximations of the model, in simple terms}
\label{app:approx}

\revo{This section explains, with elementary physics, what each simplification of the model leaves out,
why it is acceptable here, and where it stops being so.}

\subsection{The board}

\revo{\emph{Pressure instead of board.} In linear theory the water does not ``see'' the shape of the hull,
only the pressure it exerts on the free surface: the board is replaced by a footprint $L\times B$ of
uniform pressure, smoothed at the edges, whose total is the load $\Delta$. This is Havelock's idea, and it
makes the waves of the board a problem of forced oscillators (Sec.~\ref{app:waves}).

\emph{Linear waves.} The theory assumes small slopes. The rings of Fig.~\ref{fig:cork} have amplitudes
of a few centimetres and a wavelength of 1.56~m, so that $ak\simeq0.2$, while waves break at
$ak\simeq0.44$, i.e., when the height reaches about 1/7 of the wavelength~\cite{Michell1893}. Second-order
corrections are of order $(ak)^2$, a few per cent. The model is linear in the pressure, so the $\pm40\%$
oscillation of the load is not in itself a problem. Spray and breaking, which appear only at large slopes,
are left out.

\emph{The lift of a planing hull.} A fast hull inclined to the flow is pushed up by the water, like a
stone skimming on a pond; this dynamic lift, proportional to $\rho U^2$, adds to buoyancy. It matters at
$Fr_L\gtrsim1$, i.e., only at the end of the take-off ($Fr_L=1.07$ at lift-off, Table~\ref{tab:numbers}),
when the foil already carries almost all the weight.

\emph{Friction.} The skin friction of the hull is that of a flat plate, given by the ITTC 1957 line,
$C_f=0.075/(\log_{10}Re-2)^2$ with $Re=UL/\nu\sim10^6$, on a wetted area taken as proportional to the
load. A real hull lifts its bow and changes its wetted area in a more complicated way.

\emph{Slamming.} At rest the board sinks by $Mg/\rho gLB\simeq13$~cm; pumped by $\pm10$~cm, it nearly
leaves the water at the top of each stroke and hits it again on the way down. These impacts are not
described; the model only prevents the load from becoming negative.}

\subsection{The wing}
\label{app:wing}

\revo{\emph{From the wing section to the finite wing.} The vortex code computes a two-dimensional section,
i.e., a wing of infinite span, for which a thin section gives $C_L=2\pi\alpha$. On a real wing the water
escapes round the tips from the lower side, where the pressure is high, to the upper side, where it is
low, and rolls up into the two counter-rotating tip vortices of Fig.~\ref{fig:foil}(a). Between them the
vortices push the water down: this \emph{downwash} $w$ tilts the flow seen by the wing by an angle
$\alpha_i\simeq w/U$, and the section works at the effective angle $\alpha-\alpha_i$. The downwash is
proportional to the circulation, hence to the lift itself; for an elliptic distribution of lift along the
span, Prandtl's lifting-line theory gives a uniform $\alpha_i=C_L/\pi AR$~\cite{Katz2001}. Requiring the
section to work two-dimensionally at the effective angle,
\begin{equation}
C_L=2\pi\Big(\alpha-\frac{C_L}{\pi AR}\Big)\quad\Rightarrow\quad C_L=2\pi\,\frac{AR}{AR+2}\,\alpha .
\end{equation}
The longer the wing, the farther and weaker the tip vortices compared with the total lift; for our wing,
$AR=9.6$, the slope is reduced by 17\%. The price is the \emph{induced drag}: the lift, normal to the
effective flow, is tilted backward by $\alpha_i$, and its component along the motion is
$C_{D,i}=C_L\alpha_i=C_L^2/\pi eAR$, with $e\simeq0.9$ (Oswald's factor) accounting for the departure from
the elliptic loading. It is the energy spent in feeding the two tip vortices. In the model the same factor
$AR/(AR+2)$ is applied to the unsteady force, although the tip vortices also oscillate with the pumping;
this is reasonable at the small reduced frequencies of the take-off ($k_r<0.2$ above 2~m/s)\rev{; at low
speed the effect of this choice is bracketed in Sec.~\ref{app:robust}}, and a full
three-dimensional unsteady computation would be a good project.

\emph{Inviscid flow.} At the Reynolds numbers of the foil, $Re_c=Uc/\nu=2$--$5\times10^5$, viscosity acts
only in a boundary layer about 1\% of the chord thick. Its two main effects are kept: it makes the flow
leave the sharp trailing edge smoothly, which is the Kutta condition that fixes the circulation, and it
gives the profile drag, $C_{D0}=0.01$.

\emph{Stall.} Along the upper surface the pressure first falls and then rises towards the trailing edge.
The slow fluid of the boundary layer can climb this pressure hill only up to a point: beyond a critical
angle of attack it stops, reverses and separates from the surface. The lift collapses and the drag grows;
the wing behaves like a plate held across the stream, with the flow separating at both edges and a force
nearly normal to the plate. \revo{In the model, beyond $12^\circ$ the attached-flow forces are replaced,
smoothly over $4^\circ$, by those of a stalled flat plate, with normal-force coefficient
$C_N=C_{N,90}\sin\alpha$, lift $C_N\cos\alpha$ and drag $C_N\sin\alpha$. The value of $C_{N,90}$, the
coefficient of a plate normal to the flow, is bracketed by two limits: about 2 for a two-dimensional
plate~\cite{Hoerner1965} and $1.11+0.018\,AR\simeq1.28$ for a wing of aspect ratio $AR$ in the empirical
post-stall model widely used for wind-turbine blades~\cite{Viterna1982}. We take $C_{N,90}=1.8$ and test
$1.2$. Before lift-off the foil exceeds $12^\circ$ for 15--30\% of the time, with angles up to $45^\circ$.
The stalled foil still gives thrust: its normal force, tilted forward in the downstroke, works like a
paddle. With $C_{N,90}=1.2$ the minimum winds of Fig.~\ref{fig:sweep} do not change and the take-off
times change by less than 0.5~s; without any stall correction the minimum winds are again the same, and
only the times for $h_0\ge15$~cm are 1--2~s shorter.}

\emph{Dynamic stall.} When the angle of attack grows rapidly, separation is delayed: a vortex forms at the
leading edge and stays for a while on the upper surface, giving lift well beyond the static stall angle.
Insects fly with this trick. It is not included; with it the stalled foil would give more lift and thrust,
so the model is on the cautious side.

\emph{The free surface above the foil.} A wing near the surface behaves as if it had a mirror image above
the water, a vortex of opposite sign that reduces its circulation. Towing-tank measurements on a kitefoil
wing~\cite{Martinez2026} give a lift reduced by the factor $1-0.45\exp[-(d/c)^{0.7}]$, 2\% at the flying
depth $d/c=5.4$ and 0.5\% at $d/c=9$. Ventilation, air drawn down from the surface along the mast or the
wing when the foil flies too high, is not included.}

\subsection{The rider}

\revo{The heave is prescribed as a sinusoid and the angle of attack as $\alpha_m-3^\circ\cos\omega t$; the
rider is not optimized and does not react to the waves. At low speed, the pitch needed to keep this angle
of attack reaches the limit of $\pm20^\circ$ set in the model (angles from the zero-lift line; for a
cambered section the whole range is shifted by about $5^\circ$ nose-down). A real rider, pitching less,
probably stalls the foil more often. The parawing itself is not pumped: being soft, it is hard to pump,
and its pull is taken as steady.}

\subsection{What is robust}
\label{app:robust}

\revo{The absolute values of the forces are estimates. The trends with $\tau$, $Fr_L$ and $St$ do not depend
on these approximations.} \revo{The minimum winds of Fig.~\ref{fig:sweep} are insensitive to the model of
stall; the table gives, for each pumping amplitude, the minimum wind (resolution 0.125~m/s) and the
time to lift-off in a 6~m/s wind, from three complete sweeps of 115 runs:

\begin{center}\small
\begin{tabular}{@{}lccccc@{}}
\toprule
$h_0$ (cm) & 0 & 5 & 10 & 15 & 20\\
\midrule
$C_N=1.8\sin\alpha$ (reference) & 5.75 / 14.8 & 5.50 / 12.7 & 5.25 / 11.3 & $\le4.75$ / 9.6 & $\le4.75$ / 8.0\\
$C_N=1.2\sin\alpha$ & 5.75 / 14.8 & 5.50 / 12.7 & 5.25 / 11.3 & $\le4.75$ / 9.6 & $\le4.75$ / 8.4\\
no stall correction & 5.75 / 14.8 & 5.50 / 12.7 & 5.25 / 11.3 & $\le4.75$ / 8.8 & $\le4.75$ / 6.9\\
\bottomrule
\end{tabular}
\end{center}
(minimum wind in m/s / time in s). The \rev{post-stall coefficient} matters only for the most vigorous pumping, and then
only for the time, because the foil stalls mostly at low speed and large heave.

The minimum winds also depend little on the other resistances and on the time step (script
\texttt{sensitivity\_run.py}, 70 runs; minimum wind in m/s, resolution 0.125~m/s):

\begin{center}\small
\begin{tabular}{@{}lccccc@{}}
\toprule
 & reference & $R_f\times0.7$ & $R_f\times1.3$ & $D_p\times2$ & $\delta t/2$\\
\midrule
no pumping & 5.75 & 5.75 & 5.875 & 6.00 & 5.75\\
$h_0=10$~cm & 5.25 & 5.25 & 5.375 & 5.50 & 5.25\\
\bottomrule
\end{tabular}
\end{center}
Halving the time step changes the times to lift-off by less than 0.3~s. A larger hull friction or mast drag
shifts the thresholds by 0.1--0.25~m/s, but the gain due to pumping, 0.5~m/s for $h_0=10$~cm, is the same
in all cases.}

\rev{\emph{Stall hysteresis and unsteady finite-span factor.} A real wing stalls abruptly and reattaches
only at a smaller angle. With the option \texttt{HYST} of \texttt{takeoff\_run.py} the foil, once beyond
$12^\circ$, stays stalled until its angle of attack falls below $12^\circ-\texttt{HYST}$. With the option
\texttt{KAPPA\_U} the factor $AR/(AR+2)$ is applied only to the quasi-steady thin-plate force, and the
rest of the force of the vortex model is multiplied by \texttt{KAPPA\_U}; \texttt{KAPPA\_U}~$=1$ is the
opposite limit to the reference. The table gives the minimum wind (m/s, winds from 4.75 to 7.0~m/s in
steps of 0.25~m/s, the same for all rows) and, in brackets, the time to lift-off (s) in a 6~m/s wind
(script \texttt{revision\_runs.py}, 180 runs):

\begin{center}\small
\begin{tabular}{@{}lccc@{}}
\toprule
 & no pumping & $h_0=10$~cm & $h_0=20$~cm\\
\midrule
$\alpha_m=9^\circ$, no hysteresis (reference) & 5.75 (14.8) & 5.25 (11.3) & 4.75 (8.0)\\
$\alpha_m=9^\circ$, \texttt{HYST}~$=2^\circ$ & 6.00 (16.9) & 5.75 (13.3) & 4.75 (9.1)\\
$\alpha_m=9^\circ$, \texttt{HYST}~$=4^\circ$ & 6.25 (--) & 6.25 (--) & 5.75 (14.7)\\
$\alpha_m=8^\circ$, no hysteresis & 6.00 (16.8) & 5.50 (12.2) & 4.75 (8.5)\\
$\alpha_m=8^\circ$, \texttt{HYST}~$=4^\circ$ & 6.00 (16.8) & 5.50 (12.2) & 4.75 (9.0)\\
$\alpha_m=9^\circ$, \texttt{KAPPA\_U}~$=1$ & 5.75 (15.0) & 5.50 (11.5) & 4.75 (8.1)\\
\bottomrule
\end{tabular}
\end{center}
(``--'': no lift-off within 20~s at 6~m/s.) With $\alpha_m=9^\circ$ and the $\pm3^\circ$ of the pumping,
the angle of attack reaches the stall angle in every cycle, and a foil that does not reattach until
$8^\circ$ stays stalled most of the time: moderate pumping no longer helps, vigorous pumping still does.
A rider who works $1^\circ$ further from stall loses some lift, so the thresholds rise by 0.25~m/s, but
the hysteresis then has no effect on them, and the gain due to pumping is the same as in the reference.
Without the finite-span reduction of the unsteady force the gain of moderate pumping falls from 0.5 to
0.25~m/s, one step of the wind grid, and the times change by less than 0.3~s: the unsteady force reduces
the mean thrust (Fig.~\ref{fig:cycle}), so enlarging it makes pumping slightly less useful. The true
three-dimensional value lies between the two limits.}

\section{After lift-off}
\label{app:flight}

\begin{figure}[!htb]
\centering\includegraphics[width=0.6\textwidth]{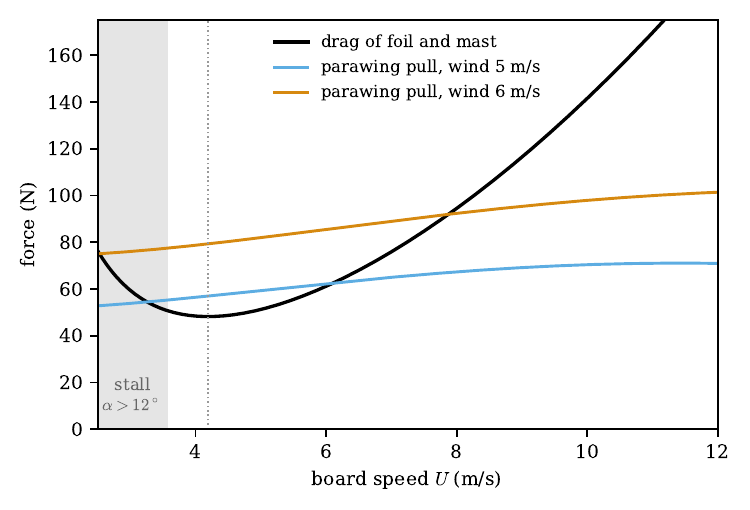}
\caption{\revo{After lift-off: drag of foil and mast and pull of the parawing on a beam reach, for true winds
of 5 and 6~m/s. The dotted line marks the speed of minimum drag, the grey band the speeds at which the foil would have to work beyond $12^\circ$\revo{ to carry the weight, i.e., where $Mg/(\tfrac12\rho U^2AC_{L\alpha})>12^\circ$, with $C_{L\alpha}=2\pi AR/(AR+2)$}; flight is sustained where the pull exceeds
the drag, and the equilibrium speed is the upper crossing.}}
\label{fig:flight}
\end{figure}

\revo{Once the board is out of the water, the wave resistance and the friction of the hull disappear, and the
foil carries all the weight. The drag of foil and mast is
\begin{equation}
D(U)=\tfrac12\rho U^2A\,C_{D0}+\frac{(Mg)^2}{\tfrac12\rho U^2A\,\pi eAR}+\tfrac12\rho U^2C_DA ,
\end{equation}
the sum of profile drag, induced drag and mast drag. The induced drag decreases as $1/U^2$, because at
higher speed the same lift needs less circulation, while the other two grow as $U^2$; the drag has a
minimum, 48~N, where they are equal, at $U\simeq4.2$~m/s, which happens to be close to the take-off speed.
Figure~\ref{fig:flight} compares $D(U)$ with the pull of the parawing (script
\texttt{flight\_equilibrium.py}):

\begin{center}\small
\begin{tabular}{@{}lccccccc@{}}
\toprule
$U$ (m/s) & 3 & 4 & 5 & 6 & 7 & 8 & 9\\
\midrule
$D$ (N) & 59 & 48 & 51 & 61 & 76 & 95 & 116\\
$F_W$, wind 6~m/s (N) & 76 & 79 & 82 & 86 & 89 & 92 & 95\\
$F_W$, wind 5~m/s (N) & 54 & 56 & 59 & 62 & 65 & 67 & 69\\
$\alpha$ needed & $17^\circ$ & $9.5^\circ$ & $6.1^\circ$ & $4.2^\circ$ & $3.1^\circ$ & $2.4^\circ$ & $1.9^\circ$\\
\bottomrule
\end{tabular}
\end{center}

In a 6~m/s wind the board accelerates after lift-off until $F_W=D$, at about 7.9~m/s (15~knots), and the
angle of attack must fall to about $2.5^\circ$: the rider pushes on the front foot. If he does not, the
foil keeps climbing until it breaks the surface, draws air (ventilation), loses its lift and the board
falls back. Keeping a constant flying height is a problem of stability in pitch, in which the stabilizer
plays the role of the tail of an aircraft; it is left to the rider in our model.

The table shows a hysteresis. In a 5~m/s wind, flight with attached flow ($\alpha<12^\circ$) can be
sustained between 3.6 and 6.1~m/s, and the lowest wind for sustained flight is 4.55~m/s (8.8~knots); but
the take-off without pumping needs 5.75~m/s (Fig.~\ref{fig:sweep}). Riders report the same: with a
light-wind setup, a parawing that flies at 6--8~knots needs about 10~knots to take off~\cite{Sroka2026}.
The difficulty is the emergence, not the flight.}

\section{Solutions to the projects}
\label{app:solutions}

\revo{\emph{1. Doppler resonance and Kelvin angle.} For Eq.~(\ref{eq:tau}), see Eq.~(\ref{eq:doppler}): the
function $\sqrt{gk}-kU$ has its maximum $g/4U$ at $k=g/4U^2$, so a forward wave exists only if
$\omega\le g/4U$. For the Kelvin angle, consider a wave crest that is stationary with respect to the
board: if its normal makes an angle $\theta$ with the course, its phase velocity must be $c=U\cos\theta$.
The energy of that wave, emitted when the board was a distance $Ut$ behind its present position, has
travelled $c_g t=\tfrac12 Ut\cos\theta$ along the normal. As $\theta$ varies, these points lie on a circle
of diameter $Ut/2$ centred at a distance $3Ut/4$ behind the board, and the tangents from the board to
the circle make the angle $\arcsin\big((Ut/4)/(3Ut/4)\big)=\arcsin(1/3)=19.47^\circ$. Estimates: a duck
paddling at 2~Hz has $\tau=1/4$ at $U=0.2$~m/s and leaves no waves ahead above that speed; a rider
pumping at 1~Hz has $\tau\simeq1.3$ at 2~m/s; a swimmer kicking at 1.5~Hz at 1~m/s has $\tau\simeq1$.}

\revo{\emph{2. Wide patch and hull speed.} For a patch of uniform pressure and width $B\to\infty$\revo{,
more precisely $k_0B\gg1$,} the transverse factor of
$|\hat p|^2$ becomes $2\pi B\,\delta(k_y)$; since $k_y=k_0\sec^2\theta\sin\theta\simeq k_0\theta$ near
$\theta=0$, $\delta(k_y)=\delta(\theta)/k_0$, and Eq.~(\ref{eq:havelock}) gives
$R_w/B=k_0^2|\hat p_x(k_0)|^2/\rho g$. With $\hat p_x=2p_0\sin(k_0L/2)/k_0$ this is Eq.~(\ref{eq:lamb}).
The 2D hump at $Fr_L=1/\sqrt\pi$ gives $U=\sqrt{gL/\pi}$: 3.9~m/s for a 5~m canoe, 4.0~m/s for a 5.2~m sea
kayak, 3.3~m/s for a 3.5~m paddleboard. In three dimensions the main hump moves to $Fr_L\simeq0.7$
(Fig.~\ref{fig:havelock}), and the speeds are about 25\% higher.} \revo{The shift is an effect of the
narrowness: with \texttt{havelock.py}, the main hump of a $1.56$~m footprint is at $Fr_L=0.56$ for
$B=8$~m and moves to 0.59 for $B=2$~m and 0.73 for $B=0.42$~m, where $k_0B\simeq0.5$. A narrow board
also radiates obliquely, and the interference of bow and stern waves is spread over a range of angles.}

\revo{\emph{3. Quasi-steady pumping.} \rev{The derivation is given in Sec.~\ref{sec:pumping},
Eq.~(\ref{eq:Tqs}); the power is $P=-\langle F_z\dot h\rangle$, and the efficiency
$\bar TU/P=1-\bar DU/P$ is limited only by the drag, while $\bar T$ grows linearly with $St$.} For the cycle of
Fig.~\ref{fig:cycle} ($\kappa=1$ for the 2D comparison, $\alpha_a=3^\circ$, $St=0.08$) the first term gives
51~N, close to the numerical quasi-steady value (52~N); the unsteady value is 40~N, a reduction
of the size expected from Theodorsen's function $C(k)$ at $k=0.09$, where $|C|^2\simeq0.7$. A positive $\alpha_a$, i.e., a smaller angle of attack
on the way up, is essential: with $\alpha_a=0$ there is no thrust at first order.}

\revo{\emph{4. Radiation of the bobbing board.} Script \texttt{waves\_validation.py}, second part, with
\texttt{tau = 0}, a square domain of $48\times48$~m (\texttt{Ly = 48}) and the bobbing frequency
(\texttt{om}) varied from 0.5 to 2.5~Hz
(load oscillating by $\pm40\%$ of the weight). The radiated power, averaged over the last three periods,
is 8, 37, 63, 78 and 49~W at 0.5, 0.75, 1, 1.25 and 1.5~Hz, and drops to a few watts above 2~Hz. The
maximum near 1.25~Hz has a simple reason: the emitted wavelength $2\pi g/\omega^2$ must be long compared
with the width of the board (1~m against 0.42~m) for the pressure to push the water coherently, and
short enough for the waves to carry energy efficiently. It is close to the natural heave frequency of
the board (a heave frequency $\sqrt{\rho gA_{wp}/M}/2\pi\simeq1.3$~Hz, with $A_{wp}\simeq0.6$~m$^2$ the waterplane area, lowered towards 1~Hz by the added mass)\rev{, but the maximum is set by the size of the footprint, not by a
resonance, which a prescribed heave cannot show. Pumping at about 1~Hz, riders drive the board where it
loses most energy to the waves: a cost, not a gain.} The decrease at high frequency also depends on the softness assumed for the edges of the
footprint.}

\revo{\emph{5. Onset of the reverse von K\'arm\'an street.} Script \texttt{uvlm\_run.py}, list
\texttt{PUMP\_CASES}, with $U=3.5$~m/s, $h_0=0.20$~m, angle of attack $6^\circ\pm6^\circ$ and $f=0.88$,
1.31, 1.75 and 2.19~Hz ($St=0.10$, 0.15, 0.20, 0.25). Within the first 4~m of wake the sheet stays
wavy up to $St\simeq0.15$, begins to concentrate at $St=0.20$ and rolls up into distinct vortices at
$St=0.25$, the range in which fish and birds swim~\cite{Taylor2003,Triantafyllou1995}. To follow the
wake farther, increase the parameter \texttt{xcut} of \texttt{Foil2D} (wake frozen beyond 40 chords).}

\revo{\emph{6. Thrust as momentum of the wake.} Script \texttt{wake\_momentum.py}. A vortex dipole, $+\Gamma$
and $-\Gamma$ at distance $d$, carries the momentum $\rho\Gamma d$ per unit span; in general a system of
vortices with zero total circulation carries $\rho\sum_j\Gamma_j(z_j,-x_j)$, the expression used for the
force in Sec.~\ref{app:vortices}. The script pumps the foil for eight cycles and compares, per unit span,
the mean thrust, the momentum of one wavelength $U/f$ of wake times $f$, and the dipole estimate
$\rho\,\Delta\Gamma\,d\,f$, with $\Delta\Gamma=\Gamma_{\max}-\Gamma_{\min}$ the circulation shed per half
cycle and $d$ the distance between the centroids of positive and negative vorticity in the wake:

\begin{center}\small
\begin{tabular}{@{}ccc|ccc|cc@{}}
\toprule
$U$ (m/s) & $f$ (Hz) & $h_0$ (m) & thrust & wake & dipole & $\Delta\Gamma$ (m$^2$/s) & $d$ (m)\\
\midrule
4.5 & 1.2 & 0.15 & 43.0 & 44.9 & 45.0 & 0.181 & 0.20\\
4.5 & 1.2 & 0.10 & 28.6 & 29.9 & 30.1 & 0.170 & 0.14\\
3.0 & 1.0 & 0.10 & 14.9 & 16.5 & 16.5 & 0.116 & 0.14\\
\bottomrule
\end{tabular}
\end{center}
(forces in N/m). The momentum of the wake and the dipole estimate agree with the thrust within 5--10\%.
The rows of vortices are closer than the stroke, $d\simeq0.7\times2h_0$: using $2h_0$ would overestimate
the thrust by 50\%. The first case is the cycle of Fig.~\ref{fig:cycle}, whose sheet does not even roll
up into distinct vortices: the momentum it carries is the same.}

\revo{\emph{7. Pumping frequency.} Script \texttt{takeoff\_run.py} with \texttt{VT = 5.5},
\texttt{H\_PUMP = 0.10} and \texttt{F\_PUMP} from 0.6 to 1.6~Hz. The time to lift-off decreases from
18.5~s at 0.6~Hz to 15.0~s at 1~Hz and 9.6~s at 1.6~Hz. The work done by the rider on the foil before
lift-off, $\int(-F_z\dot z)\,\dd t$, is about 280~J below 1~Hz and 400--550~J above: pumping faster gets
the board out of the water sooner, at a higher cost and with a mean power that rises from about 15 to
50~W. These energies depend on the stall correction and should be taken as estimates; a complete answer
should also add the work that goes into the waves and into the vertical motion of the rider's body,
which the model does not compute. Figure~\ref{fig:sweep} answers the question on the amplitude.}

\rev{\section*{Acknowledgments}
I thank Alina Kornelli and Amocean Studios for permission to use the frames of
Fig.~\ref{fig:sequence}\rev{ from her video of a take-off}, and an anonymous referee of an earlier version for comments that improved the
discussion of the model and of its limits.

\section*{Author declarations}
The author has no conflicts to disclose. The author used an AI assistant (Claude, Anthropic) for
literature searches, for writing and testing the simulation codes and for drafting the text; he checked
the results within his competence and takes sole responsibility for the content.

\section*{Codes and movies}
\label{sec:data}
Ten Python scripts, with all parameters set at the top, reproduce the figures and tables; they need
Python~3 with numpy, scipy and matplotlib, ffmpeg for the movies, and preferably numba. With numba, one
coupled take-off of 20~s takes about half a minute on one core of a laptop, and the sweep of
Fig.~\ref{fig:sweep}, 115 runs, a few minutes on ten cores. \rev{The scripts and two movies, the
simulated take-off (Movie~1, \texttt{movie1\_takeoff.mp4}, made by \texttt{takeoff\_run.py}) and the
foil wake (Movie~2, \texttt{movie2\_foil\_wake.mp4}, made by \texttt{uvlm\_run.py}), both slowed
down two times, are provided as ancillary files of this arXiv preprint, with a README. The video of
the real take-off in Fig.~\ref{fig:sequence} can be seen on the rider's channel~\cite{Kornelli}.}}

\end{document}